\pdfoutput=1
\documentclass[journal]{IEEEtran}
\usepackage{graphicx}
\usepackage{mathptmx}
\usepackage{amsmath}
\usepackage{booktabs}
\usepackage{cite}
\usepackage{eso-pic}
\AddToShipoutPictureBG*{\AtPageLowerLeft{\raisebox{0.33in}{\makebox[\paperwidth]{\parbox{\textwidth}{\fontsize{6.5}{7.8}\selectfont
\copyright~2026 IEEE. Personal use of this material is permitted. Permission from IEEE must be obtained for all other uses, in any current or future media, including reprinting/republishing this material for advertising or promotional purposes, creating new collective works, for resale or redistribution to servers or lists, or reuse of any copyrighted component of this work in other works.}}}}}

\begin{document}

\title{The World as a Second Information Path\\ in the Internet of Federated Digital Twins}

\author{Tao~Yu,~\IEEEmembership{Member,~IEEE}
\thanks{T. Yu is with the Department of Electrical and Electronic Engineering, Institute of Science Tokyo, Tokyo, Japan (e-mail: yutao@ieee.org).}}

\maketitle

\begin{abstract}
Digital-twin (DT) federations exchange information over cyber links, but the twinned systems share a world. One twin's actuation reaches another's observations along a path nobody provisions, so a twin can act on a consequence before its cause's notice arrives. This paper models both paths as superimposed graphs, defines \emph{actionable causal inversion}, and gives a per-edge method: each receiver's measured influence profile compiles into a causal-consistency contract discharged by a sender's lead, a faster path, or a receiver's hold-off, with intent always sent and state only on residual information. A roadside twin's 41 days of records and a simulated energy edge cross half inversion near one inversion number with different tails. The sender's notification policy, not the broker's location, decides how often the road edge inverts, waiting is affordable on the energy edge but costly on the road, and residual-information requests cut state traffic 36\% below periodic push at equal error.
\end{abstract}


\section{Introduction}

\IEEEPARstart{D}{igital} twins are no longer solitary. Individual DTs are being interconnected into federations, the Internet of Federated Digital Twins (IoFDT)~\cite{iofdt}, and research has refined how twins exchange information through twin freshness, network architecture, and task-oriented transmission~\cite{aot,dtn,semcom}. Embodied artificial intelligence (AI) now brings the densest federations yet. Robots and automated vehicles from different vendors, each with a vendor-side twin, enter shared campuses, roads, and factories whose infrastructure carries its own twins. All of this work optimizes the same thing, the cyber path between twins. This paper is about the other path, the world the twins share.

\begin{figure*}[!t]
\centering
\includegraphics{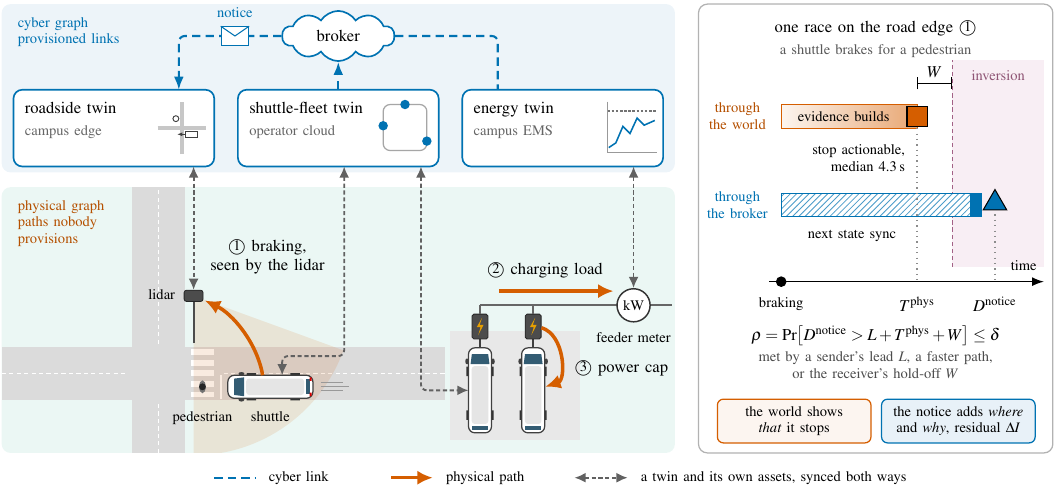}
\caption{A campus DT federation and its two information paths. Left: three twins above the world they share, each synchronized both ways with its own assets (gray). Cyber links (dashed blue) run through a broker. Physical paths (solid orange) carry one twin's actuation into another twin's observations, \textcircled{\scriptsize 1}~a shuttle's braking into the roadside twin's lidar, \textcircled{\scriptsize 2}~the fleet's charging load into the energy twin's feeder meter, and \textcircled{\scriptsize 3}~a charger power cap back into the fleet's telemetry. Right: one race on the road edge. The stop becomes actionable at the roadside twin at $T^{\rm phys}$ (square), and the notice that rides the fleet twin's next state sync arrives at $D^{\rm notice}$ (triangle), an inversion because it lands after $T^{\rm phys}+W$.}
\label{fig:concept}
\end{figure*}

When one twin acts, the others can learn of it through the shared environment with no federation message involved. A shuttle's braking reaches a roadside twin through its lidar, and a fleet's charging reaches a campus energy twin through the feeder meter (Fig.~\ref{fig:concept}). This \emph{physical information path} is provisioned by no one, yet it is active whenever the coupling is observable. It has two consequences for federation design. A twin may act on a consequence before the message carrying its cause arrives, and a twin may already know what a message would tell it. Notices that ride a twin's periodic synchronization or a polling integration arrive seconds to minutes after the action, the range in which physical coupling becomes observable, so both consequences arise.

For one receiver's inputs, the timing of sensing against communication has been formalized, with an application-set window that the links must meet~\cite{popovski}. Distributed systems treat causality outside the messaging substrate as a hidden channel~\cite{catocs}, and control theory studies implicit communication through actions~\cite{grover}. These settings judge a message by its delivery time against a window the application sets. A federation needs a different criterion: its twins and their actions are independent, and what matters is whether an action's context reaches another operator before the consequence becomes actionable there. What is missing is the physical path as a federation element, an edge whose statistics each receiver can measure, an obligation either operator can discharge, and a rule for what must still be sent.

This paper builds that element in four steps. A \emph{dual-topology} model makes physical influence an inter-twin edge whose influence profile each receiver learns from its own observations and from late notices. A causal-consistency contract, compiled from the profile and the receiver's operating constraints, is discharged by the sender's lead time, the network's deadline, or the receiver's hold-off. \emph{Semantic cyber supplementation} always sends intent and provenance and sends state only when the receiver's residual information is large. A campus federation evaluates the chain on a road edge whose influence profiles are measured on 41 days of a deployed roadside twin and an energy edge simulated under demand control, whose cohorts take minutes to surface. Read adversarially, the same edge yields a \emph{resilience--leakage duality}.

\section{A Dual-Topology Model of DT Federation}

Consider a campus where a shuttle operator's twin and the campus roadside twin share an intersection. A shuttle brakes for a pedestrian (Fig.~\ref{fig:concept}, right). The roadside twin sees the braking in its lidar tracks but cannot tell a stop from an ordinary slowdown until the shuttle is nearly at rest, a median 4.3\,s after braking begins (Section~\ref{sec:case}). That delay, collected over many stops, is the edge's influence profile. If the shuttle's twin forwards the stop with its next periodic state report, the report can arrive after the roadside twin has already revised what it publishes about the shuttle. The consequence then became actionable before its cause, an actionable causal inversion. When the report does arrive, its stopping point and its reason are what the lidar could not supply, and that part is its residual information.

A federation is described not by its cyber links alone but by two superimposed graphs over the same twins (Fig.~\ref{fig:concept}). The \emph{cyber graph} holds the provisioned links, the \emph{physical graph} a directed edge from one twin to another whenever, in some action class and context, the first's actuation reaches signals the second observes. That edge set is structural, recording which influences are possible. Layered cyber-physical descriptions are standard. What departs is the physical layer's role as an information path between twins, with statistics that enter federation design. On a campus, a shuttle fleet couples to the roadside twin through shared roads and to the energy twin through charging load, and the energy twin couples back through charger power limits. Such coupling can be designed out, a road and a feeder per operator, but embodied-AI deployments converge on shared space because dedicated resources do not scale.

Everything quantitative about such an edge follows from the \emph{coupling law}, a context-conditioned model linking one twin's actuation history to another's observations. Context may include exogenous drivers and the receiver's pre-intervention state, but not post-intervention mediators, which would remove the pathway being measured~\cite{ccdi}. When one twin intervenes, evidence accumulates at another as a log-likelihood ratio over its own observations. The \emph{physical influence time} $T^{\rm phys}$ is the instant it crosses a threshold set for prescribed false-alarm and miss rates, and its distribution, the \emph{influence profile} $F(t\,|\,z,c)$ for action class $z$ in context $c$, is what the federation stores. It depends on the receiver's instrumentation as much as on the coupling law, so it is stored per receiver, and it records the probability that an influence never becomes observable, the states never delegable to physical inference. What a message still adds given those observations is a residual (Section~\ref{sec:supp}).

The edges' profiles form the federation's influence-profile matrix, indexed by ordered pair, action class, and context, maintained like any other twin model. Between distrusting operators, each receiving twin builds its own profiles from its own history, since even a late notice identifies the class, provenance, and time of a past intervention. Too late to prevent the inversion is not too late to learn. The notice dates the intervention on the sender's clock and the receiver dates the evidence on its own, so an offset shifts the learned profile by the offset; profiles are therefore learned on a common time reference such as NTP or GNSS, and the residual offset bound enters the contract as a margin.

Twins range from one robot to a whole system~\cite{dtn}, and the edge matters wherever actions arise independently of the twin that must respond. A coordinator that already holds an action's context when it decides is causally consistent by construction, as a single operator commanding every actuator is. Independent controllers that report asynchronously are not, even when every report lands in one central twin, because the race then runs on the reporting path. Centralizing data moves the edge, and centralizing control removes it only where operators cede their controllers, which no operator of a public road can require of the vehicles on it.

The physical path fails by unobservability rather than packet loss, and it obeys no network policy.

\section{Causal Consistency Between Federated Twins}
\label{sec:causal}

\subsection{Actionable Causal Inversion}

Lateness by itself is harmless, since every notice carries a timestamp and the history can be reconstructed afterward. The failure is that a consequence becomes actionable before its cause arrives: local evidence crosses the threshold and the twin commits before the notice lands. This is \emph{actionable causal inversion}. Not every class inverts, and an inversion is a race lost, not yet a loss incurred: what it costs depends on whether the missing context would have changed the action (Section~\ref{sec:case}).

A happens-before relation built from cyber messages alone is causally incomplete once twins affect one another through the world, a hidden channel in the sense of Cheriton and Skeen~\cite{catocs}, here structural because the environment is the object twinned. The response may be locally correct, as an unknown-input observer's estimate of the disturbance would be~\cite{uio}, while the twin's causal model of its environment stays wrong until another operator's context arrives, often too late to change the action.

\subsection{Lead Time, Hold-Off, and the Contract}

An action announced before execution gains its announcement lead time $L$ in the race. What decides the risk is how much lead an announcement can carry, more than whether the action was planned. Reactive maneuvers, protective actions, and autonomous decisions about a twin's own plant are decided moments before execution, and a plan revised after its announcement loses its lead. These are the binding cases: a vehicle braking for a pedestrian, or an energy twin capping charger power when its forecast exceeds a contract.

For these actions the receiving twin may wait. The \emph{causal hold-off window} $W$ is the longest it may defer an otherwise actionable response while awaiting context, acting on the notice if one arrives and on local evidence once it expires. The receiver's operating constraint bounds it. The bound $W_{\max}$ is the time until a deferred response can no longer meet its limit, such as the energy left in a demand window before its average exceeds the contract, projected from what the receiver holds at the alarm. Deferring the response to untwinned change has its own price, which grows with the share of change originating outside the federation. The window applies only to reversible coordination decisions, which certified safety functions bypass.

Writing $D^{\rm notice}$ for the time from the sender twin's holding an action's context to the notice's becoming usable at the receiver, synchronization and polling waits included, and $L$ for how long that moment precedes the action, the requirement on the cyber federation becomes a per-edge, per-action, per-context \emph{causal-consistency contract}
\begin{equation}
\rho \;=\; \Pr\!\left[\,D^{\rm notice} \,>\, L +{} T^{\rm phys} + W\,\right] \;\le\; \delta
\label{eq:contract}
\end{equation}
with $\delta$ the inversion-risk budget for that edge. Lead time, a faster path, and patience add margin to the same race, so the contract has duals. Holding the window fixed it compiles into a notification deadline, holding the network fixed into a required hold-off. Either can discharge it, and the duals differ in price from edge to edge (Section~\ref{sec:case}). A lost notice never arrives, so for influences that do become actionable the loss rate is a floor on $\rho$ that no window removes.

The contract is a joint probability and holds whatever the dependence between the two delays. What is known about $D^{\rm notice}$ decides how it is compiled. A hard bound $d$ meets the contract whenever $d$ stays below the $\delta$-quantile of $L+T^{\rm phys}+W$. A mean or median is no such bound. A delay distribution must be combined with the profile through their joint behavior; a common cause such as congestion that slows both paths is where independent sampling misleads. An estimated profile carries sampling error, so a confidence bound replaces its quantile, and a clock-offset bound adds to the margin. A false alarm opens the window early and inverts when the influence arrives inside it and the notice after it, so a detector's false-alarm rate $\lambda$ adds a term of order $\lambda W$ that the compilation includes.

\subsection{Relation to Prior Formulations}

For one receiver's several inputs, the race between sensing and communication is formalized through a time window of integration, an application-set window that yields a link deadline and a violation probability~\cite{popovski}. The contract keeps that form and changes three things. Its design object is the influence profile, learned per receiver, action class, and context and including the mass that never becomes observable, where the window was an input. Its obligation binds independent operators and either may discharge it, so the duals become a choice between a sender's lead or network and a receiver's patience. The same edge also decides what must still be sent. Dwell time in switched control and debouncing in alarm logic wait for an interval set by the plant or the signal~\cite{dwell}. Here the interval is set by another operator's notification path and priced by untwinned change. The objective for inter-twin communication is therefore not minimal latency but notification before actionable consequence. Physics sets the clock, and the receiver decides how much causal slack it can afford.

\section{Physical-Inference-Aided Federation}
\label{sec:supp}

The same coupling that endangers consistency also carries useful information, and a federation that models it stops paying twice. An energy twin can learn from its feeder that charging load rose, as non-intrusive load monitoring identifies charging sessions~\cite{nilm}, unless untwinned loads of the same size hide them (Section~\ref{sec:case}). For co-located robots and vehicles, perception of the shared space is the primary means by which embodied agents learn each other's effects, a classical multi-agent principle~\cite{stigmergy} raised to the federation level.

The two paths carry different semantics. The physical path can substitute redundant consequence updates, but cannot reliably carry provenance or intent. A feeder reveals that charging rose, not that it is planned, attributable to one fleet, and ending at 10:25. A lidar reveals that a vehicle slows, not that it will stop. Cyber announces intent, physics reveals consequence. Contract and supplementation are halves of one rule. Send causal context ahead of consequences, and stop resending consequences the world has already delivered.

For a message $M$ about a latent effect $Z$ the receiver cares about, say the charging demand behind a feeder's load, the residual value is
\begin{equation}
\Delta I \;=\; I\!\left(Z;\, M \,\middle|\, Y,\, C\right)
\label{eq:residual}
\end{equation}
the information it adds given the receiver's observations $Y$ and context $C$, an increment rather than a coding rate. Intent and provenance are cyber-mandatory under the contract, since consequences reveal neither, and \eqref{eq:residual} governs state. For state, the receiver's estimator supplies the quantity as the expected reduction of its posterior entropy by the pending message; for a linear-Gaussian estimator observing $Z$ directly with noise variance $R$, this is $\Delta I = \tfrac{1}{2}\log_2(1+v/R)$ bits for prior variance $v$, so a threshold on posterior spread is one on $\Delta I$.

\begin{figure}[!t]
\centering
\includegraphics{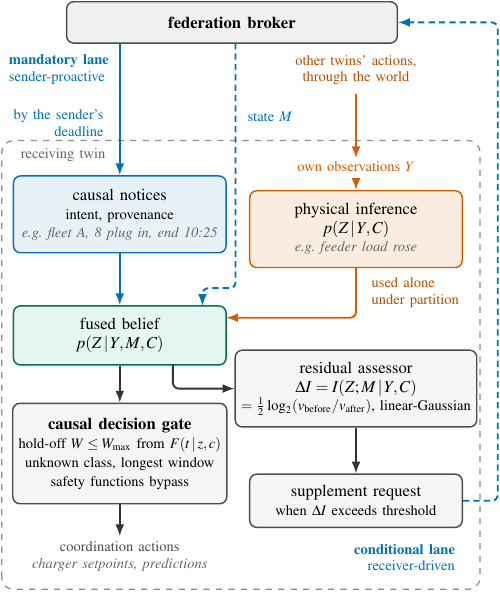}
\caption{Receiver-side architecture. The world delivers the consequences of other twins' actions into the receiver's own observations (orange). Examples in italics follow the energy edge. The implementation sequence is (1)~list the physical edges, (2)~estimate each edge's profile per action class from late-notice labels, (3)~set $W_{\max}$ from the operating constraint, (4)~compile \eqref{eq:contract} into a sender deadline or a hold-off $W\le W_{\max}$, (5)~on an alarm whose class is still unknown, wait the longest window the admissible classes require, then act on the notice or on local evidence, (6)~request state when $\Delta I$ exceeds its threshold, (7)~under partition, fall back to physical-only estimates.}
\label{fig:arch}
\end{figure}

Only the receiver knows what it has inferred, so supplementation is receiver-driven, with two lanes on opposite logic (Fig.~\ref{fig:arch}): causal notices are sender-proactive under the contract of Section~\ref{sec:causal}, state supplements requested only when $\Delta I$ exceeds a threshold. Because provenance never leaves the cyber path, the audit trail survives what the reduction removes, redundant state.

Three boundaries distinguish this design. It schedules against information the world has delivered, without routing data over the physical path. Event-triggered communication~\cite{etc} and dead reckoning send what a receiver's model cannot predict through a trigger that sender and receiver co-design; here the receiver estimates unilaterally, without the sender's model or a negotiated trigger, bounded by observability rather than protocol. Semantic communication compresses against shared knowledge bases~\cite{semcom}; here the side information is the self-updating physical world.

Under a cyber partition, such federations degrade toward the physical-only floor rather than fail-stopping, an availability property for fleets sharing space.

\section{Case Study of a Campus DT Federation}
\label{sec:case}

\subsection{Twins, Edges, and Method}

The campus federation of Fig.~\ref{fig:concept} has two edges whose evidence differs in kind (Table~\ref{tab:config}). A roadside twin built and operated by the author fuses two lidars and three cameras at an intersection of the Ookayama campus of the Institute of Science Tokyo and publishes tracked road users at 20\,Hz. Its records of 41 days are replayed here, each recorded vehicle standing for a member of an operated fleet. Its motion onset is estimated afterward from smoothed positions, and the roadside twin's own causal detectors decide when a start or a stop becomes actionable. Detector thresholds are set on 11 calibration days, and results come from the 29 remaining days with core events. Each race pairs a measured profile with a notification delay composed of the sender twin's synchronization policy and a network delay measured from a public-5G client through a campus or cloud broker to a wired receiver. The records hold anonymous tracks without images; the lidar hosts keep within 0.7\,ms of the fusion server, far below the profiles' spread.

The energy edge is simulated, since no campus fleet charges on a metered feeder: a one-second simulation couples a shuttle fleet to a sub-feeder under the 30-minute demand control that sets Japanese high-voltage contracts. Table~\ref{tab:config} lists both edges' parameters, detectors, estimators, and runs. Code, configurations, seeds, and the roadside records are available from the author on request. Every rate carries a 95\% interval, Wilson for proportions and bootstrap over events or episodes otherwise, bracketed for headline numbers, and every hold-off is compiled on the upper confidence bound of calibration data and evaluated on held-out data.

\begin{table*}[!t]
\caption{The two edges of the campus federation, their mapping onto the model, and their configuration}
\label{tab:config}
\centering
\footnotesize
\renewcommand{\arraystretch}{1.12}
\begin{tabular}{@{}p{28mm}p{72mm}p{72mm}@{}}
\toprule
 & Road edge, measured & Energy edge, simulated\\
\midrule
Sender, receiver & each recorded vehicle as a fleet member; roadside twin & shuttle-fleet twin; campus energy twin, and back for the cap\\
Action classes & start and stop in straight motion inside a 50\,m core & cohorts of 2, 4, 8 of 12 shuttles; charger power cap\\
Physical path & 2 lidars at 20\,Hz and 3 cameras, early fusion and tracking & sub-feeder meter every 1\,s or 30\,min; fleet telemetry every 10\,s\\
Onset & hinge fit to centred Savitzky--Golay speed from positions; actuator lag 0, 0.3\,s as sensitivity & dispatch; first binding cap\\
Detector, false alarms & start, causal speed from positions 0.7\,m/s above its 2\,s minimum for 0.2\,s, 0.5 per 100 passages; stop, at rest 0.3\,s after moving or a 6\,m/s drop, 3.9 per 100 passages & one-sided CUSUM, reference half of a 20\,kW session, calendar baseline, threshold 2,880\,kW$\cdot$s for 1 per 8\,h, a rate the compilation carries; fleet, sequential test on power deficit\\
Notification & at the action or with a 1 or 5\,s state sync, phase uniform; publish over a public 5G network, Nagle's algorithm off, to receipt on a wired host, on one clock over 1\,h, median 33\,ms through the campus broker and 31\,ms through a cloud broker, 99th percentiles 177 and 169\,ms & webhook, or polling every 60 or 300\,s, plus lognormal network delay, median 50\,ms and log-sd 0.5, and 0.1\,s processing\\
Decision, constraint & 1\,s motion prediction published to the federation; hold-off delays untwinned vehicles & charger power under 30\,min demand control; contract demand priced at an illustrative 1,800\,JPY per kW-month\\
Background, noise & real traffic; detectors calibrated on 11 days & model values, no campus data: base 250$\pm$60\,kW daily, AR(1) 6\,kW; untwinned 2--10\,kW steps every 300\,s on average; meter noise 2\,kW\\
Fleet & recorded traffic & 20\,kW chargers, 25\,min sessions; trips Exp(600\,s); travel 120$\pm$20\,s; supplementation and partition use cohorts of 4 without demand control, with CC-CV taper and 10\% power spread, plug-in and unplug announced at once\\
Estimator & offline 1\,s constant-velocity prediction for the cost of missing intent & linear-Gaussian, announced plan as prior mean, one noise parameter identified on calibration seeds; a request when the pending message's expected gain $\Delta I=\tfrac12\log_2(v_{\rm before}/v_{\rm after})$ reaches $\theta_r$\\
Data, runs & 41 days of records; 732 starts and 1,561 stops on 29 held-out days, the 88\% and 99\% with a fresh observation at onset, less the 1.1\% of starts detected within the detector's 0.2\,s persistence of their estimated onset; hold-offs compiled on the earlier half of those days, validated on the later half; intervals bootstrap events, 20 notice draws each & 2\,h episodes at 1\,s, 1{,}000 to 10{,}000 per point, disjoint calibration and validation seeds\\
\bottomrule
\end{tabular}
\end{table*}

\subsection{Influence Profiles, Measured and Simulated}

\begin{figure}[!t]
\centering
\includegraphics{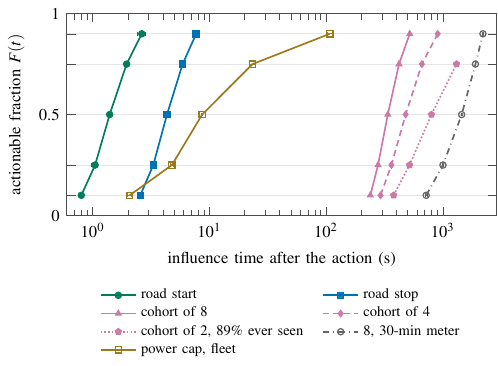}
\caption{Influence profiles on one time axis, marked at the 10th, 25th, 50th, 75th, and 90th percentiles with 95\% intervals. Road starts and stops are measured on held-out days. Charging cohorts, a cohort seen through a 30-minute meter, and the fleet's view of a power cap are simulated. A series ends at the last of these percentiles it reaches.}
\label{fig:profiles}
\end{figure}

A start becomes actionable a median 1.4\,s [1.3, 1.5] after the vehicle begins to move, and a stop 4.3\,s [4.2, 4.5] after braking begins (Fig.~\ref{fig:profiles}). Stops take longer because here slowing and stopping look alike until the vehicle is at rest, so the twin declares a stop only then and still miscalls 3.9 rolling stops in 100 passages. Context shifts the profile. In the densest third of scenes a stop takes 4.5\,s against 4.2\,s in the sparsest, with disjoint intervals. Both profiles are learned in place, each onset serving as the label a late notice would carry, and hold-offs compiled on the earlier half of the days hold on the later half (Section~\ref{sec:contracts}): for stops under a 5\,s synchronization, 8.3\% [7.4, 9.4] against a 10\% budget.

On the energy edge, a cohort of eight shuttles becomes actionable at the energy twin a median 338\,s [336, 341] after dispatch, and smaller cohorts later (Fig.~\ref{fig:profiles}). The feeder also carries untwinned building loads switching in steps of a few kilowatts, and at one false alarm per 8\,h they hide single sessions, only 52\% of which are ever detected. Cohorts thus surface as sessions accumulate, and 89\% of two-shuttle cohorts are ever seen; the unobservable mass marks single sessions as states for the cyber path. Without untwinned switching, the cohort medians fall within 4 to 30\,s of the order-statistic prediction $\tau+T_{\rm det}+\mu\ln 2/k$ (travel time $\tau$, detector delay $T_{\rm det}$, mean trip $\mu$, cohort size $k$), with no parameter fitted, so on a dedicated circuit a first profile follows from fleet parameters before any notice is observed. A 30-min billing meter delays the eight-shuttle cohort to a median 24\,min, longer than any notification path in Table~\ref{tab:config}, so better instrumentation creates the obligation.

\subsection{Inversion and One Transition}

\begin{figure}[!t]
\centering
\includegraphics{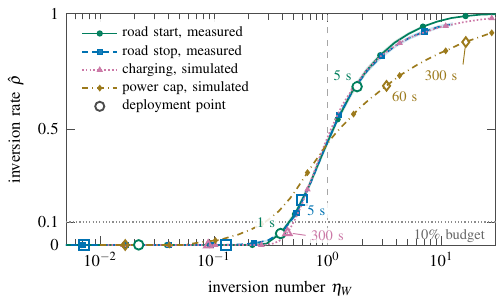}
\caption{Inversion rate against the inversion number. Road curves pair measured profiles with a scaled notification delay and carry 95\% bands, and charging and power-cap curves are simulated. Hollow markers are deployment points, a notice at the action and 1 and 5\,s state synchronizations on the road and a webhook and 60 and 300\,s polling on the energy edge, labeled by period where they leave zero. The dotted line marks a 10\% budget.}
\label{fig:collapse}
\end{figure}

An edge's \emph{inversion number} $\eta_W$ is its median notice delay over its median influence-plus-hold-off time. Sweeping notification delay, road starts and stops measured in seconds and simulated power caps and charging cohorts from seconds to minutes all cross 50\% inversion at $\eta_W$ between 1.07 and 1.27 (Fig.~\ref{fig:collapse}), close to unity. The normalization does not fix the tails, which a contract budgets. Keeping inversion below 10\% needs $\eta_W$ below 0.3 to 0.5 depending on the edge, and the transitions span 0.4 to 1.9 decades, set by the spread of both the profile and the notice delay. The inversion number therefore locates an edge, while its contract is compiled from the tails.

On the road, the sender's policy decides where the edge sits. A notice sent at the action inverts 0.1\% [0.0, 0.1] of starts. A notice riding the sender twin's next 1\,s state synchronization inverts 5.0\% [4.2, 5.8] of starts, and one riding a 5\,s synchronization 68\% [67, 70]. With the vehicle on the same cellular link, moving the broker from the cloud to the campus changes no rate by more than 0.5 percentage point. These rates time the race from the kinematic onset; a 0.3\,s actuator lag before it would lower them to 0.2\% and 63.0\%.

Announcement cannot always lead. A pedestrian, cyclist, or vehicle entered the stopping vehicle's path in the 3\,s before braking began for 14\% [13, 16] of stops, a median 1.3\,s before, and braking followed the entry within 1\,s for 6.2\% [5.1, 7.5] of all stops, leaving an announcement under a second to lead. For stops, 1\,s of lead lets a 5\,s synchronization meet a 10\% budget without hold-off (8.5\%); starts need more than 3\,s (11.8\%). The power cap is the energy edge's unplannable action. Its consequence reaches the fleet's telemetry a median 9\,s after the cap binds, so a notice relayed by 60\,s polling arrives late for 69\% [68, 69] of binding caps and by 300\,s polling for 88\%, while a webhook sent at the cap removes them. The planned cohort is the opposite case. Its consequence surfaces in minutes, and the default 300\,s polling path inverts only 5.3\% [4.9, 5.8] of eight-shuttle cohorts.

\subsection{Contracts in Operation}
\label{sec:contracts}

Inversion costs what the missing context would have changed. Between a stop's onset and the twin's learning of it, from its detector or a notice, its published 1\,s prediction of the vehicle strays by more than 1\,m in 95\% of stops without a notice and in 18\% with one sent at the action. Under a 5\,s synchronization the start edge needs a 3.3\,s hold-off for a 10\% budget, its false-alarm term below rounding, and the later half of the days gives 7.5\% [6.5, 8.4]. The price falls on untwinned vehicles. For each start of one, the twin keeps publishing a standing vehicle for 3.3\,s, and when the wait ends its 1\,s prediction is off by a median 9.4\,m, for up to 4.4 starts an hour in the core. A notice sent at the action meets the same budget at no such price, so on the road the affordable dual is the sender's.

When a cohort alarm threatens the contract, the energy twin can still act a median 15\,min later by hindsight when the window binds. Its own computation at the alarm, from the metered energy, a forecast inside an envelope calibrated to 95\% coverage, and the fleet's rating, admits, when it binds, a median 5\,min and at least 2.9\,min in 95\% of cases; the envelope held at the first alarm in 98.2\% of held-out runs. The default path needs a 7\,s hold-off for a 5\% budget, and closed loop gives 4.5\% [4.1, 4.9], so on this edge the receiver's patience is affordable. With integration three times slower the hold-off grows to 9\,min, which the hindsight window covers in all but 0.5\% of alarms but the admissible wait in only 21\%; closed loop gives 4.6\% [4.2, 5.0] inversions and no added overshoot, and a twin that bounds each hold by its admissible wait inverts 22.4\% [21.5, 23.2]. Where the hold-off exceeds the admissible wait, the contract assigns the remaining obligation to the sender's lead or notification path. With integration ten times slower the required wait exceeds even the hindsight window in 48\% of cases, and waiting it out overshoots the contract by 15.89\,kW on average, against 0.98\,kW for acting at once and 0.20\,kW for a 15\,min announcement, so there the budget should follow the cost.

Section~\ref{sec:causal}'s uncertainties act on the compiled contract as follows, each in closed loop. On the slower path at a 5\% budget, a common cause that slows notices and charging together gives 4.9\% [4.5, 5.3] with a hold-off compiled from the joint distribution, while one compiled from independent marginals waits 9.3 instead of 7.6\,min and gives 1.2\%, so independence errs on the safe side. A 60\,s clock offset gives 8.4\%, and the offset bound as a margin 4.6\%. On the default path at a 5\% budget, 1\% notice loss gives 5.4\% when ignored and 4.5\% at the loss floor, and a profile learned under on-demand trips gives 5.7\% on phase-locked ones, against 4.5\% after relearning.

\subsection{Supplementation and Partition}

\begin{figure}[!t]
\centering
\includegraphics{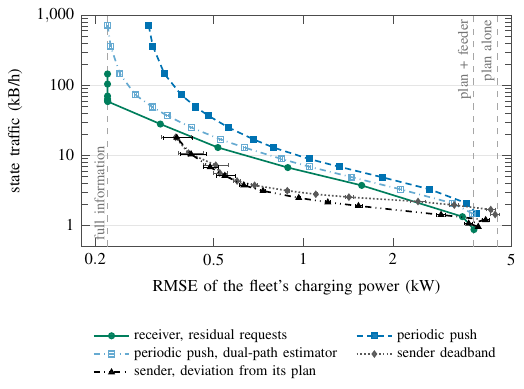}
\caption{State traffic against the energy twin's error on the fleet's charging power, simulated, with causal notices sent and counted for every policy. Markers are threshold settings, and horizontal bars are 95\% intervals of the error. Dashed verticals mark the labeled references.}
\label{fig:traffic}
\end{figure}

Inside the road core the roadside twin holds a fresh lidar fix on a passing vehicle in 99.6\% of 100\,ms intervals, so streamed states would repeat it. On the energy edge, with intent and provenance always sent, state supplements cover what notices cannot carry, each battery's taper and the spread between vehicles (Fig.~\ref{fig:traffic}). The announced plan alone keeps the energy twin within an RMSE of 4.5\,kW of the fleet's charging power, the feeder refines that to 3.7\,kW, and the feeder alone gives 14.3\,kW, so intent carries most of the information and physics refines it. At 1\,kW, periodic push needs 9.5\,kB/h into a message-only estimator and 7.3 once the feeder enters it, and residual-information requests need 6.1, a 36\% [35, 37] saving over periodic push. Sender triggers are cheaper still, a deadband on its own power at 2.9\,kB/h and a trigger on deviations from its announced plan at 2.4, because the sender knows exactly what the plan omitted; the receiver's lane buys autonomy and, against periodic push, the recovery below. The receiver's requests carry 0.95 bits of expected residual information each on average, and the empirical log-variance reduction they achieve, measured from the squared error before and after each request, is 1.004 [0.998, 1.010] times the filter's expected gain on validation seeds; by bin of expected gain the observed reduction rises with the expectation while their ratio spans 0.54 to 2.66, so the expectation ranks requests while its scale holds only in aggregate.

Severing the broker for 30\,min, notices included, shows the duality's bright half. The feeder-only estimate, untouched, is the control at 17.4\,kW during the outage. The message-only estimator degrades to 51\,kW, and the dual-path estimator settles onto the feeder's level at 17.5\,kW. Once the link returns, the receiver's requests resynchronize it in 110\,s, against 620\,s for periodic push on the same estimator and 930\,s message-only.

\section{Resilience--Leakage Duality and Open Problems}

The partition experiment showed the physical path as an availability floor. Read adversarially, it is a path no access control governs. The roadside twin of Section~\ref{sec:case} timed 6,162 starts and stops of vehicles it does not operate, with no message from any operator. Between distrusting operators with perfect network-layer isolation, each fleet's operations stay inferable from another twin's perception and the campus metering, as load-monitoring privacy showed~\cite{nilmprivacy}; encryption protects every packet but conceals neither the load curve nor the trajectory. Resilience and leakage are two readings of one edge, and a federation wanting the first must budget for the second.

Physical inference also opens an attack surface beyond false-data injection~\cite{fdi}, \emph{physical causal spoofing}, real actions whose signature implies a false cross-twin cause, such as a staged maneuver read as another fleet's action, with no packet forged and no sensor tampered.

Three problems are ripe. The first is learning the physical graph across distrusting domains without exposing proprietary models, where directed-information tests address confounding~\cite{ccdi} but keeping measurement error from inventing edges is unsolved. The second is strategic senders. A vendor that reads the leakage argument can shape actuation to defeat inference, whereupon estimation becomes a game and profiles stop being stationary. The third is density. Another road user entered the path of 14\% of the stops above, and as independently operated twins multiply, detection turns into attribution. Whether contracts survive there is the central open problem for embodied-AI infrastructure.

Profiles and races are measurable on deployed twins, as the roadside twin shows; operating contracts and residual scheduling there is the next step. The choice for architects is not whether this path carries information, but whether the federation models it.

\end{document}